%% file: main.tex
\documentclass[runningheads,a4paper]{llncs}
\usepackage{orcidlink}

\usepackage[dvipsnames]{xcolor} 

\hypersetup{
    colorlinks=true,       
    linkcolor=blue,        
    citecolor=green, 
    urlcolor=blue          
}

\usepackage[utf8]{inputenc}
\usepackage[T1]{fontenc}
\usepackage{graphicx}
\usepackage{amsmath,amssymb}
\usepackage{booktabs}
\usepackage{xcolor}
\usepackage[ruled,vlined,linesnumbered]{algorithm2e}
\usepackage{tikz}
\usepackage{pgfplots}
\pgfplotsset{compat=1.17}
\usetikzlibrary{arrows.meta,positioning,calc}
\usepackage{array}
\definecolor{tkblue}{HTML}{1F6FEB}
\definecolor{tknavy}{HTML}{0F2747}
\definecolor{tkgray}{HTML}{64748B}
\definecolor{tkamber}{HTML}{B45309}

\begin{document}
\title{TEMPO-P: Evidence-Aware Temporal Path Optimization for Ordered Multimodal Event Retrieval in Video}
\titlerunning{TEMPO-P: Evidence-aware Temporal Path Optimization}
%

\author{
Minh-Huy Tran$^{1}$\orcidlink{0009-0004-0535-5879} \and
Minh-Khoi Nguyen$^{1}$\orcidlink{0009-0000-0813-6576} \and
Van-Thinh Vo$^{1}$\orcidlink{0009-0009-4815-1397} \and
Anh-Quan Nguyen-Tran$^{1}$\orcidlink{0009-0000-3966-1795} \and
Duy-Tan Nguyen$^{1}$\orcidlink{0009-0008-8732-7079} \and
Loi Nguyen Khanh$^{\dag}$\orcidlink{0000-0003-4300-491X}
}


\authorrunning{M.H. Tran et al.}
%
\institute{
HCMUT EE Machine Learning \& IoT Lab, \\
Ho Chi Minh City University of Technology, VNU-HCM, Vietnam, \\[2pt]
\texttt{\{huy.tranminh2005, khoi.nguyenminh82005, thinh.vovan,  quan.nguyenquan12, tan.nguyen2313054, nkloi\}@hcmut.edu.vn}}

\maketitle              
\begingroup
\renewcommand{\thefootnote}{\ensuremath{\dagger}}
\footnotetext[2]{Corresponding author.}
\endgroup

\begin{abstract}
Ordered multimodal event retrieval asks for one video and one keyframe per event of a query,
in the order in which the events are described, where each event may be characterized by
visual content, on-screen text or speech. Existing temporal alignment methods score events
by visual similarity only, so an event defined by a caption or a spoken phrase cannot be
represented, and they align per-event candidates, so one weakly retrieved event can discard
the correct video. We propose TEMPO-P, which builds candidate videos as a union over events
and modalities, scores every keyframe with visual and graded OCR/ASR evidence in a single
event score, selects a temporally ordered, compact path by an exact dynamic program that is
linear in the number of candidate keyframes, and distributes a limited submission budget
over the best videos. We evaluate it on five organizer queries of the Ho Chi Minh City AI
Challenge and on 36 queries written by six laboratory teams after all parameters were fixed
and without access to system outputs. TEMPO-P matches
the DANTE-style visual-only dynamic programming baseline on purely visual queries (R@1 0.42
for both), reaches R@1 0.38 on queries containing an event defined only by on-screen text,
and outperforms our previous per-event retrieval pipeline (R@1 0.36 vs.\ 0.11), although
this comparison does not isolate the contribution of individual components. Component
ablations reduce R@1 to 0.25 without textual scoring, 0.22 without dense scoring, and 0.28
without candidate union; removing budget allocation leaves R@1 unchanged but lowers R@10
from 0.47 to 0.39. Error analysis on multi-event queries identifies first-event localization
as a recurring failure mode, while separate single-event tests show that unrecognized OCR/ASR
cues remain a limitation.

\end{abstract}
\input{secs/intro}
\input{secs/related-work}

\input{secs/method}

\input{secs/setup}
\input{secs/results}
\input{secs/cases}
\input{secs/conclusion}
\input{secs/ack}

%
%
%
\bibliographystyle{splncs04} 
\begingroup
\raggedright
\bibliography{refs}
\endgroup
%




\end{document}

%% file: secs/intro.tex
\section{Introduction}
\label{sec:intro}

Locating a specific moment in a large video collection is a central task of interactive
video retrieval~\cite{lokovc2023interactive,do2023news}. Vision--language models make
free-text keyframe search possible~\cite{radford2021learning}, and practical systems
complement it with Optical Character Recognition (OCR), Automatic Speech Recognition (ASR)
and object metadata, because users often remember a word shown on screen or a phrase that
was spoken rather than the visual appearance of a scene~\cite{heller2022multi,amato2024visione,vo2025enhanced}.

A harder variant asks for several moments of the \emph{same} video in a given order. In
the \emph{Temporal Retrieval and Alignment of Key Events} (TRAKE) task of the Ho Chi Minh
City AI Challenge, a query describes a sequence of key events, e.g.\ successive cooking
steps, and the system must return a video together with one representative keyframe per
event, in the correct temporal order~\cite{do2025toward}. We call this setting
\emph{ordered multimodal event retrieval}: each event may be characterized by visual
content, by on-screen text, by speech, or by a combination of them.

Recent TRAKE methods treat the problem as sequence alignment and solve it by dynamic
programming over keyframe similarities~\cite{luu2025integrated,nguyen2025vidalign}. These
methods score events by visual--semantic similarity only. This leaves two gaps. First, an
event whose defining evidence is textual (a caption naming a shop, a phrase spoken by a
reporter) has no representation in the alignment objective: OCR and ASR are available in
the surrounding system as separate search modes or late filters, but not inside the
alignment. Second, when candidate videos are obtained per event before alignment, a single
weakly retrieved event can remove an otherwise correct video from consideration.

We address both gaps with \textbf{TEMPO-P}, an evidence-aware temporal path optimization
method that runs inside EVISTA, our interactive multimodal retrieval system. The
contributions of this paper are:
\begin{itemize}
  \item \textbf{An evidence-aware formulation of ordered multimodal event retrieval}, in
  which visual, OCR and ASR evidence enter one alignment objective, so that an event can be
  grounded by visual content, by text or speech, or by both. Our multi-event evaluation
  covers visual and OCR evidence; ASR evidence is evaluated on single-event queries.
  \item \textbf{TEMPO-P}, which combines union-based candidate construction,
  evidence-aware event scoring, an exact monotone dynamic program with a compactness
  penalty that runs in time linear in the number of candidate keyframes, and budget-aware
  ranking of output tuples.
  \item \textbf{An evaluation that separates query sources and failure causes}: five
  organizer queries used during development, 36 queries written by six teams of our
  laboratory after all parameters were fixed and without access to system outputs, grouped
  by evidence type, comparisons with a visual-only dynamic program in the style of DANTE
  and our previous per-event pipeline, component ablations of textual scoring, candidate
  union, dense scoring and budget allocation, and robustness tests on query phrasing,
  parameters and unverified textual cues.
\end{itemize}

On these 36 queries, TEMPO-P matches visual-only alignment on purely visual
queries (R@1 0.42 for both) and reaches R@1 0.38 on queries that contain an event defined
only by on-screen text, which visual-only alignment cannot express. The analysis also
identifies where the method fails: in the localization of the first event of a sequence,
and whenever OCR or ASR does not recognize the cue a user remembers.

%% file: secs/related-work.tex
\section{Related Work}
\label{sec:related}

\paragraph{\textbf{Temporal alignment for ordered events.}}
Early interactive systems handled temporal queries by retrieving each part independently
and combining the results under temporal constraints~\cite{heller2022multi}; Vo et
al.~\cite{vo2025enhanced} extend this to cross-modal events followed by temporal
re-ranking. Recent TRAKE-oriented methods formulate the task as sequence alignment.
VidAlign~\cite{nguyen2025vidalign} fuses per-event scores by temporal dynamic programming,
DANTE~\cite{luu2025integrated} applies dynamic programming over keyframe similarities
with a soft temporal penalty, and MADTempo~\cite{vu2027madtempo} aggregates scores over
sequential video segments with query augmentation. Moment-retrieval methods with temporal
re-ranking~\cite{tran2025towards} and bidirectional temporal
search~\cite{nguyen2025lightweight} address related single-query settings. All of these
methods score events by visual--semantic similarity. TEMPO-P shares their dynamic
programming core, but changes what enters it: the per-event score includes OCR/ASR
evidence and may consist of that evidence alone, and the set of videos to align is built
by a union over events and modalities.

\paragraph{\textbf{Multimodal retrieval and OCR/ASR in alignment.}}
Joint embedding models such as CLIP~\cite{radford2021learning} and
BEiT-3~\cite{wang2023image} underlie most interactive retrieval systems;
VISIONE~\cite{amato2024visione} adds object, color and metadata search, and LLM-based query
expansion has also been explored~\cite{ma2024leveraging}. Natural-language moment
localization~\cite{gao2017tall,anne2017localizing,lei2021detecting} retrieves one interval
per query inside a given video. In these systems OCR and ASR act as standalone search modes
or as filters on visual results~\cite{heller2022multi,amato2024visione,vo2025enhanced}, and
ranked lists can be combined by late fusion such as reciprocal rank
fusion~\cite{cormack2009reciprocal}. Neither form gives a textually defined event a score
at every keyframe, which is what a temporal alignment needs. Dynamic-programming alignment
of video with step sequences, from dynamic time warping~\cite{sakoe1978dynamic} to
Drop-DTW~\cite{dvornik2021drop} and cross-task alignment~\cite{zhukov2019cross,han2022temporal},
operates on a single similarity matrix. TEMPO-P builds that matrix from visual and textual
evidence together. Compared with DANTE~\cite{luu2025integrated}, the closest
dynamic-programming method, TEMPO-P additionally accepts events defined only by OCR/ASR,
supports an optional hard maximum gap $\Delta$, aligns only the union of visual and textual
hits rather than all videos, and returns up to $C_{\max}$ ranked tuples instead of
one path per video.

\paragraph{\textbf{Relationship to our previous system.}}
Our earlier work~\cite{vo2025enhanced} presented a multimodal retrieval system with query
expansion and cross-modal temporal event retrieval, in which the events of a sequence may be
described with different query modalities; each event is retrieved by its own channel and
the results are then re-ranked under temporal constraints. Our implementation reuses the
keyframe selection and multimodal indexing infrastructure of that system
(Sec.~\ref{sec:repr}), but does not use its query-expansion or cross-modal temporal
re-ranking procedure. The contribution of this paper is TEMPO-P, which introduces the
formulation of ordered retrieval as path optimization with textual evidence
\emph{inside} the per-keyframe event score, including evidence-only events; candidate union
with dense scoring of all keyframes of the candidate videos; the exact linear-time dynamic
program with a compactness penalty; and budget allocation over videos. The query sets,
experiments, ablations and analyses reported here are likewise new and do not appear
in~\cite{vo2025enhanced}.

%% file: secs/method.tex
\section{Method}
\label{sec:method}

\subsection{Problem Formulation and Indexed Evidence}
\label{sec:repr}

An ordered query $Q=\langle q_1,\dots,q_N\rangle$ describes $N$ events in temporal order.
Each event $q_i=(q_i^{\mathrm{v}},q_i^{\mathrm{o}},q_i^{\mathrm{a}})$ consists of a visual
description, an on-screen text cue and a speech cue, any of which may be empty. The answer
is a video $V$ and a tuple $F=(f_1,\dots,f_N)$ of keyframes of $V$ with
$f_1<\dots<f_N$~\cite{do2025toward}. Under a limited submission budget, a system returns a
ranked list of at most $C_{\max}$ such tuples.

TEMPO-P runs inside EVISTA, our interactive retrieval system, and reads its indices. A
\emph{keyframe} is an indexed frame, identified by its video and its frame index; keyframes
are selected at shot changes by the adaptive segmentation of our previous
system~\cite{vo2025enhanced}. Each keyframe carries a visual embedding
(jina-embeddings-v5-omni~\cite{honicke2026jina}; BEiT-3~\cite{wang2023image} and
PE-CLIP~\cite{bolya2025PerceptionEncoder} are also indexed), OCR text
(EasyOCR~\cite{easyocr2024} detection, VietOCR~\cite{vietocr2020} recognition) and the
PhoWhisper~\cite{PhoWhisper} speech segments that contain it. Vectors are stored in Qdrant
and text in MongoDB Atlas, where OCR and ASR transcripts are matched by fuzzy full-text
search that tolerates recognition errors such as missing diacritics.

Table~\ref{tab:notation} defines the notation. The evidence weights $w$ encode the
preference verbatim $>$ fuzzy $>$ none; they were fixed by design and not tuned.

\begin{table}[h]
\centering\scriptsize
\setlength{\tabcolsep}{4pt}
\renewcommand{\arraystretch}{1.1}
\caption{Notation and matching functions.}
\label{tab:notation}
\begin{tabular}{@{}p{0.25\linewidth}p{0.71\linewidth}@{}}
\toprule
Symbol & Definition\\
\midrule
$f^{(1)}<\dots<f^{(T_V)}$ & the $T_V$ keyframes of video $V$ in temporal order; $\iota(f^{(t)})=t$\\
$\phi$, $s(q,f)$ & joint text--image embedding; $s(q,f)=\cos\big(\phi(q^{\mathrm{v}}),\phi(f)\big)$\\
$\mathrm{ANN}(q,K)$ & the $K$ keyframes with the highest $s(q,f)$ over the collection\\
$\mathcal{M}^{\mathrm{o}}(q)$, $\mathcal{M}^{\mathrm{a}}(q)$ & keyframes whose OCR text matches $q^{\mathrm{o}}$; keyframes inside a speech segment $[\tau^{s},\tau^{e}]$ whose transcript matches $q^{\mathrm{a}}$\\
$w$ & match weight: $1$ (verbatim), $\max(1-0.02r,0.5)$ ($r$-th fuzzy OCR match), $0.9$ (fuzzy ASR match)\\
$e^{\mathrm{o}}(q,f)$ & $\max w(g)$ over $g\in\mathcal{M}^{\mathrm{o}}(q)$ with $|f-g|\le5$ frames, else $0$\\
$e^{\mathrm{a}}(q,f)$ & $\max w$ over matching speech segments containing $f$, else $0$\\
$e(q,f)$ & textual evidence $\max(e^{\mathrm{o}},e^{\mathrm{a}})\in[0,1]$\\
\bottomrule
\end{tabular}
\end{table}

\begin{figure}[h]
\centering
\includegraphics[width=\textwidth]{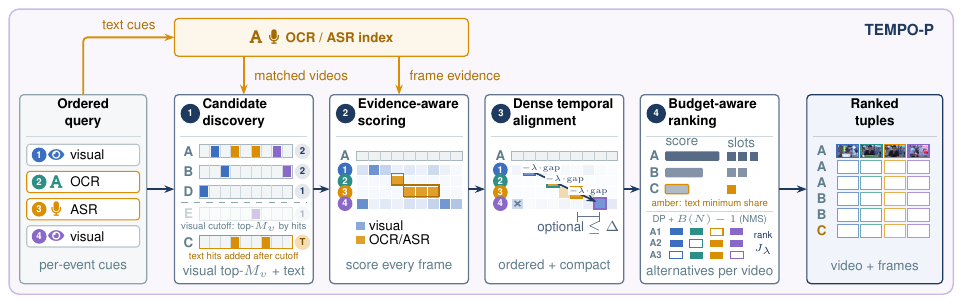}
\caption{TEMPO-P. (1) Candidate videos are the union of per-event visual hits and OCR/ASR
matches. (2) Every keyframe of a candidate video is scored for every event; OCR/ASR
evidence (amber) is added to the visual score and alone defines events described only by
text. (3) A dynamic program selects one keyframe per event in temporal order, penalizing
temporal spread. (4) The submission budget is shared among the best videos.}
\label{fig:search_tempo_p}
\end{figure}

For a video $V$, TEMPO-P solves
\begin{equation}
\label{eq:problem}
F^\star_V=\operatorname*{arg\,max}_{F}\ J_\lambda(F)\quad\text{s.t.}\quad
f_1<\dots<f_N,\quad f_{i+1}-f_i\le\Delta,
\end{equation}
and ranks videos by $J^\star_\lambda(V)=J_\lambda(F^\star_V)$, with $J_\lambda$ defined in
Sec.~\ref{sec:dp}. It proceeds in four stages (Fig.~\ref{fig:search_tempo_p}).

\subsection{Candidate Union}
\label{sec:cand}
Let $\mathrm{vid}(\cdot)$ map a set of keyframes to the videos that contain them, and let
$\mathcal{T}_i$ be the first $K_{\mathrm{txt}}=110$ keyframes of
$\mathcal{M}^{\mathrm{o}}(q_i)\cup\mathcal{M}^{\mathrm{a}}(q_i)$ (80 verbatim and 30 fuzzy
matches). The candidate videos are
\begin{equation}
\label{eq:cand}
\mathcal{V}=\mathrm{Top}_{M_v}\Big(\bigcup_{i=1}^{N}\mathrm{vid}\big(\mathrm{ANN}(q_i,M)\big)\Big)\ \cup\ \bigcup_{i=1}^{N}\mathrm{vid}(\mathcal{T}_i),
\end{equation}
where the visual union is ranked by the number of events that hit each video and truncated
to $M_v$ videos. The union replaces the usual requirement that every event appear among the
top-$M$ results of a common video: with that intersection, a single event that the encoder
retrieves poorly removes the correct video before any alignment takes place
(Fig.~\ref{fig:recall}).

\subsection{Evidence-Aware Scoring}
\label{sec:score}
For every keyframe $f$ of every $V\in\mathcal{V}$ and every event,
\begin{equation}
\label{eq:score}
\sigma_i(f)=
\begin{cases}
s(q_i,f)+\beta\,e(q_i,f) & \text{if } q_i^{\mathrm{v}}\neq\emptyset,\\
\beta\,e(q_i,f) & \text{otherwise (evidence-only event).}
\end{cases}
\end{equation}
Scoring is dense: every keyframe of a candidate video is scored, not only those returned by
$\mathrm{ANN}$, so that the correct keyframe of a weakly retrieved event can still be
selected. OCR/ASR evidence thus enters the alignment objective itself, rather than a late
fusion of ranked lists~\cite{cormack2009reciprocal}, and an evidence-only event, which has
no visual description, still receives a score at every keyframe. Graded weights let a
verbatim match dominate fuzzy ones without discarding the latter.

\subsection{Temporal Path Optimization}
\label{sec:dp}
A tuple is scored by
\begin{equation}
\label{eq:obj}
J_\lambda(F)=\sum_{i=1}^{N}\sigma_i(f_i)-\lambda\sum_{i=1}^{N-1}\big(\iota(f_{i+1})-\iota(f_i)\big).
\end{equation}
The second term prefers compact alignments over paths assembled from similar but distant
shots. Spread is counted in keyframe steps; since keyframes are placed at shot changes, this
counts intervening shots and gives $\lambda$ the same meaning across videos.
Problem~\eqref{eq:problem} is solved exactly by a layered dynamic program, in the spirit of
dynamic time warping~\cite{sakoe1978dynamic} and DP-based video
alignment~\cite{zhukov2019cross,dvornik2021drop}:
\begin{align}
D_1(t)&=\sigma_1\big(f^{(t)}\big),\label{eq:dp0}\\
D_i(t)&=\sigma_i\big(f^{(t)}\big)+\max_{t'<t,\ f^{(t)}-f^{(t')}\le\Delta}\big(D_{i-1}(t')-\lambda(t-t')\big),\label{eq:dp}\\
J^\star_\lambda(V)&=\max_t D_N(t),\qquad F^\star_V=\mathrm{backtrack}(D_N).\label{eq:dpend}
\end{align}

\paragraph{Complexity.} Computing $\sigma$ costs $O(N\,T_{\mathrm{cand}}\,d)$ for the
$T_{\mathrm{cand}}=\sum_{V\in\mathcal{V}}T_V$ candidate keyframes and embedding dimension
$d$. Evaluated naively, Eq.~\eqref{eq:dp} costs $O(N\,T_V^2)$ per video. Because
$-\lambda(t-t')=\lambda t'-\lambda t$, the inner maximum is a sliding-window maximum of
$D_{i-1}(t')+\lambda t'$ over the window allowed by $\Delta$, maintained with a monotone
deque, so the dynamic program costs $O(N\,T_{\mathrm{cand}})$ in total and scoring
dominates.

\subsection{Budget Allocation}
\label{sec:budget}
A submission holds at most $C_{\max}$ tuples. Spending them all on the best video wastes the
budget when that video is wrong, so the top-$K_v$ videos by $J^\star_\lambda$ share the slots
in proportion to $\pi(V)\propto\exp J^\star_\lambda(V)$, with a minimum share for videos
supported by OCR/ASR matches. Within a video, $\mathcal{C}_i(V)$ holds the DP keyframe of
event $i$ and the next $B(N)-1$ keyframes by $\sigma_i$ after temporal non-maximum
suppression, and the valid (ordered) tuples of $\prod_i\mathcal{C}_i(V)$ are emitted in
decreasing $J_\lambda$. We use $B(N)=10,4,3,3,2$ for $N=2,\dots,6$, i.e.\ at most 64--243
tuples per video. This stage only distributes the budget; it adds no ranking signal beyond
$J_\lambda$.

%% file: secs/setup.tex
\section{Experimental Setup}
\label{sec:setup}

\paragraph{\textbf{Collection and implementation.}} Experiments use the video collection
of the Ho Chi Minh City AI Challenge 2026 (news, cooking, travel, lecture and cycling
broadcasts, and stationary traffic cameras), indexed as about $9.2\times10^5$ keyframes with
jina-embeddings-v5-omni in Qdrant. All runs share one configuration: $M=300$, $M_v=40$,
$K_v=5$, $C_{\max}=100$, $\beta=0.3$, $\lambda=0.005$ and no maximum gap $\Delta$. Queries
are in Vietnamese and are encoded without translation.

\paragraph{\textbf{Query sets.}} We use three sets that differ in origin and purpose and
report them separately.

\emph{(A) Organizer queries.} Five TRAKE queries for which the organizers released
reference answers: four with visual descriptions only (Q1--Q4, 3--4 events) and one whose
second event is identified by an on-screen caption (Q5). They were inspected while
developing TEMPO-P, so we treat them as a development set for case analysis, not as
evidence of generalization. They are not the official competition evaluation.

\emph{(B) Cross-team TRAKE set.} After all parameters above had been fixed, six teams of
our laboratory, which build retrieval systems for the same challenge and exchange practice
queries, each wrote six TRAKE queries in the organizers' style: 36 queries on 36 further
videos (traffic-camera videos excluded, as in the challenge). One team is ours; its queries
were written by a member who did not develop TEMPO-P. The task constraint, fixed before
writing, is that of the organizer queries: successive key events within one contiguous
segment. Writers chose such a segment (median 37\,s, at most 120\,s), inspected its
keyframes, wrote the event descriptions and marked one anchor keyframe per event. A member
of another team then checked each query: the descriptions, the event order, the anchors and
the reference ranges. Writers and checkers did not run TEMPO-P or DANTE and saw no result
before the set was fixed. The reference range of an event is computed from its anchor
without any retrieval model: each keyframe is reduced to a $32{\times}32$ gray-level
thumbnail, and the range is extended to the neighboring keyframe on each side while that
keyframe's Pearson correlation with the anchor thumbnail is at least $0.85$ and it lies
within 25\,s of the anchor; the first keyframe that fails either test stops the extension
on that side. Queries have four events (one has three; 143 in total). By the evidence that
defines their events, 12 queries are purely visual (\emph{Vis.}), 11 add an OCR cue to
visual descriptions (\emph{+OCR}), and 13 contain at least one event identified only by
on-screen text (\emph{Text}; 15 such events). Every OCR cue was checked to be recognized
within $\pm5$ frames of its anchor, so results on the Text and +OCR groups hold under
correct recognition. The set contains no ASR cues.

\emph{Pilot set.} During pilot annotation, a first set of 36 queries placed the events of a
query several minutes apart (median span 5.4\,min), which violates the task constraint
above. We therefore revised the annotation protocol to contiguous segments and excluded the
pilot queries from all reported results. On the pilot set, TEMPO-P, the visual-only DP and
both variants of the previous pipeline all scored close to zero (R@1 $=0$). Neither the code nor any parameter of TEMPO-P or of the baselines was
changed between the pilot run and the run on set B.

\emph{(C) Robustness variants.} (i)~A \emph{keyword} version of set B, in which each visual
description is rewritten as the noun phrases a user would typically type (e.g.\ ``knife,
shiitake mushroom, wooden board''), with OCR cues unchanged. (ii)~Parameter sweeps over
$\beta\in\{0.1,0.3,0.5\}$ and $\lambda\in\{0,0.0025,0.005,0.01\}$ on set B. (iii)~A
\emph{cue-recognition} test on 38 single-event known-item and question-answering queries from
our team's practice set; for 17 of them a textual cue (a name, a slogan, a spoken phrase)
was extracted \emph{from the query text} and fixed before any run, without checking whether
OCR or ASR had recognized it. This is the only test in which recognition errors are not
excluded by construction.

\paragraph{\textbf{Metrics.}} A returned tuple is correct if it lies in the target video and
every event falls within $\pm30$ frames ($\approx$1.2\,s) of its reference frame or range.
We report R@$k$, the fraction of queries with a correct tuple among the first $k$ returned
($k=1,10$), and, among queries whose target video is returned, the fraction of events
localized within the tolerance. In the single-event test, a keyframe is correct within
$\pm25$ frames of the reference range.

\paragraph{\textbf{Compared methods.}} \emph{Visual-only DP (DANTE).} We re-implement
DANTE~\cite{luu2025integrated} as dense dynamic programming over visual similarities with a
soft temporal penalty. It uses the same encoder, keyframes, $\lambda$ and recurrence
(Eq.~\ref{eq:dp}) as TEMPO-P and returns one path per video, but its candidate videos are the
visual ones only: it removes both the OCR/ASR-supported candidate expansion and the textual
term of the event score. Its comparison with TEMPO-P therefore measures the combined effect
of the two. Since TEMPO-P ranks the optimal path of its best video first, the two rank-1
outputs are directly comparable; R@10 is not, since the visual-only DP returns no
alternative tuples.

\emph{Previous pipeline.} The TRAKE pipeline our system used in the qualifying round of the
challenge, before TEMPO-P replaced it for the final round: a video is selected by a monotone
dynamic program over the per-event top-$M$ hits only (so every event must appear among
them), each event is then localized sequentially inside that video by nearest-neighbor
search restricted to frames after the previous event, and OCR/ASR matches are injected as
additional candidates; a \emph{visual-only} variant omits them. It differs from TEMPO-P in
candidate construction, scoring density and the localization procedure at once, so it
compares complete pipelines and does not isolate any single component.

\emph{Component ablations.} In addition to binary evidence $e\in\{0,1\}$ (\emph{binary
$e$}) and removal of the compactness penalty ($\lambda=0$), we evaluate four variants on set
B. \emph{Full pool, $\beta=0$} retains the full candidate pool and dense scoring but removes
the textual contribution to the event score. \emph{Union, no dense scoring} retains union-based
candidate discovery but restricts scoring to retrieved per-event keyframe candidates rather
than every keyframe in each candidate video. \emph{Dense scoring, no union} retains dense
scoring and textual evidence within the candidate videos, but disables the addition of OCR/ASR-
retrieved videos to the visual candidate pool. \emph{No budget allocation} disables the per-video
allocation of the output budget while keeping candidate generation, scoring and alignment
unchanged. These variants evaluate component effects under the stated implementation; they do
not establish that component effects are independent of one another. VidAlign~\cite{nguyen2025vidalign},
MADTempo~\cite{vu2027madtempo} and the temporal re-ranking of our previous
system~\cite{vo2025enhanced} were not re-implemented on this index, and we make no
performance claim relative to them.

%% file: secs/results.tex
\section{Results}
\label{sec:results}

\subsection{Overall Results and Ablations}
\label{sec:res-main}

Table~\ref{tab:main} reports the organizer queries (set A) and set B by query type. On set
B, TEMPO-P retrieves a correct tuple at rank~1 for 36\% of the queries and within the first
ten for 47\%. Its R@1 is similar across the three groups (0.42, 0.27, 0.38): queries with a
text-defined event are retrieved about as often as purely visual ones, under correct
recognition (Sec.~\ref{sec:setup}).

\begin{table}[h]
\centering\scriptsize
\setlength{\tabcolsep}{3.2pt}
\caption{Results on the organizer queries (set A: R@1 on Q1--Q4, rank of the first correct
tuple on Q5) and on set B (R@1 by query type, R@1 and R@10 over all 36 queries). n.e.: not
expressible; --: not run or not comparable. Best values in bold.}
\label{tab:main}
\begin{tabular}{@{}lccccccc@{}}
\toprule
 & \multicolumn{2}{c}{Set A} & \multicolumn{5}{c}{Set B}\\
\cmidrule(lr){2-3}\cmidrule(l){4-8}
Method & Q1--Q4 & Q5 & Vis.\ (12) & +OCR (11) & Text (13) & R@1 & R@10\\
\midrule
\textbf{TEMPO-P}                     & \textbf{0.50} & 3 & \textbf{0.42} & 0.27 & \textbf{0.38} & \textbf{0.36} & \textbf{0.47}\\
\;visual-only DP (DANTE-style)$^{\ddagger}$ & \textbf{0.50} & n.e. & \textbf{0.42} & 0.18 & n.e. & 0.19$^{\dagger}$ & --\\
\;binary evidence $e\in\{0,1\}$      & \textbf{0.50}$^{*}$ & not found & \textbf{0.42} & 0.27 & \textbf{0.38} & \textbf{0.36} & \textbf{0.47}\\
\;no penalty ($\lambda=0$)           & 0.25 & \textbf{2} & 0.25 & \textbf{0.36} & 0.23 & 0.28 & \textbf{0.47}\\
\midrule
Previous pipeline                    & 0.25 & 22 & 0.17 & 0.00 & 0.15 & 0.11 & 0.17\\
Previous pipeline, visual only       & --   & -- & 0.17 & 0.00 & 0.00 & 0.06 & 0.11\\
\bottomrule
\multicolumn{8}{@{}l}{\scriptsize $^{*}$Q1--Q4 carry no textual cue.\quad $^{\dagger}$counts the 13 Text queries as failures.}\\
\multicolumn{8}{@{}l}{\scriptsize $^{\ddagger}$no textual evidence in the candidate pool or in the event score.}
\end{tabular}
\end{table}

\begin{table}[t]
\centering\scriptsize
\setlength{\tabcolsep}{4pt}
\caption{Component ablations on set B. Values are R@1 by query type and overall R@1/R@10.}
\label{tab:components}
\begin{tabular}{@{}lccccc@{}}
\toprule
Variant & Vis. (12) & +OCR (11) & Text (13) & R@1 & R@10\\
\midrule
\textbf{TEMPO-P (full)} & \textbf{0.42} & \textbf{0.27} & \textbf{0.38} & \textbf{0.36} & \textbf{0.47}\\
Full pool, $\beta=0$ & 0.42 & 0.18 & 0.15 & 0.25 & 0.33\\
Union, no dense scoring & 0.25 & 0.18 & 0.23 & 0.22 & 0.31\\
Dense scoring, no union & 0.42 & 0.27 & 0.15 & 0.28 & 0.36\\
No budget allocation & 0.42 & 0.27 & 0.38 & 0.36 & 0.39\\
\bottomrule
\end{tabular}
\end{table}

\paragraph{Textual evidence.} The component ablations in Table~\ref{tab:components} isolate
textual scoring more directly than the visual-only DP comparison. With the full candidate pool
and dense scoring retained, setting $\beta=0$ reduces R@1 from 0.36 to 0.25 and R@10 from
0.47 to 0.33. R@1 remains 0.42 on purely visual queries, but falls from 0.27 to 0.18 on +OCR
queries and from 0.38 to 0.15 on Text queries. This indicates that textual scoring contributes
to retrieval when cues are available, especially for events defined only by on-screen text. The
remaining correct tuples in the Text group under $\beta=0$ do not show that the text cue is
used: a tuple can still be selected from visual evidence for other events and temporal constraints.

The visual-only DP differs from TEMPO-P by removing textual evidence from both candidate
construction and event scoring (Sec.~\ref{sec:setup}). On purely visual queries no cue exists,
so the candidate pools coincide and the comparison is exact: both reach 0.42 (0.50 on Q1--Q4),
i.e. adding textual evidence does not degrade visual alignment. On +OCR queries, R@1 rises from
0.18 to 0.27, while the full-pool $\beta=0$ ablation remains at 0.18. Because the latter keeps
the expanded pool, this difference supports a contribution from the textual scoring term on
this subset. With only 11 +OCR queries, the result remains indicative. The visual-only DP is a
DANTE-style re-implementation on our index; its R@10 is not comparable because it returns no
alternative tuples. When the target video is returned, TEMPO-P localizes 73\% of the events
within the tolerance and the visual-only DP 65\%.

\paragraph{Candidate union and dense scoring.} Disabling dense scoring while retaining
candidate union reduces R@1 from 0.36 to 0.22 and R@10 from 0.47 to 0.31. The reduction
appears across all query groups: R@1 falls from 0.42 to 0.25 on Vis., from 0.27 to 0.18 on
+OCR, and from 0.38 to 0.23 on Text. Disabling candidate union while retaining dense scoring
reduces R@1 to 0.28 and R@10 to 0.36. In this variant, Vis. and +OCR remain at 0.42 and 0.27,
whereas Text falls to 0.15, consistent with the role of OCR/ASR-derived candidate videos when
the event has no visual description. These ablations suggest complementary roles for candidate
expansion and dense scoring, although their effects may interact.

\paragraph{Budget allocation.} Removing per-video budget allocation leaves R@1 unchanged at
0.36 but lowers R@10 from 0.47 to 0.39. Thus, in this evaluation, budget allocation does not
change the top-ranked result but helps place correct alternatives within the first ten outputs.

\paragraph{Compactness penalty.} Its effect depends on the query. Without it, purely visual
queries lose the first rank to distant look-alike shots (0.42$\to$0.25; Q2 in
Sec.~\ref{sec:cases}), whereas +OCR queries gain (0.27$\to$0.36), presumably because the OCR
evidence already anchors the correct shots, so the penalty can only pull an event toward a
nearer but wrong neighbor. R@10 is unchanged: the penalty reorders tuples already in the
budget.

\paragraph{Graded evidence} is a design choice rather than a demonstrated gain: on set B it
makes no difference. Graded and binary weights differ only for fuzzy matches; on Q5, binary
evidence gives fuzzy matches of the caption the same weight as the verbatim one, and the
correct tuple is no longer returned. This single query is supporting, not conclusive,
evidence.

\begin{figure}[h]
\centering
\begin{tikzpicture}
\begin{axis}[width=0.9\linewidth,height=3.9cm,xmode=log,log basis x=10,
  xtick={10,50,100,500,1000},xticklabels={10,50,100,500,1000},
  xlabel={per-event retrieval depth $K$},ylabel={recall},ymin=0,ymax=1,
  legend columns=2,legend style={font=\footnotesize,at={(0.5,1.03)},anchor=south,draw=none},
  grid=both,grid style={gray!20},
  tick label style={font=\footnotesize},label style={font=\footnotesize}]
\addplot[tkblue,thick,mark=*] coordinates
  {(10,0.267)(50,0.333)(100,0.4)(500,0.467)(1000,0.6)};
\addplot[tkamber,thick,mark=square*] coordinates
  {(10,0.0)(50,0.25)(100,0.25)(500,0.25)(1000,0.25)};
\addplot[tkblue,thick,dashed,mark=o] coordinates
  {(10,0.391)(50,0.555)(100,0.617)(500,0.766)(1000,0.828)};
\addplot[tkamber,thick,dashed,mark=square] coordinates
  {(10,0.056)(50,0.139)(100,0.25)(500,0.417)(1000,0.611)};
\legend{per-event (Q1--Q4), full chain (Q1--Q4),
        per-event (set B), full chain (set B)}
\end{axis}
\end{tikzpicture}
\caption{Per-event versus full-chain recall of visual top-$K$ retrieval on Q1--Q4 (solid)
and on the visual events of set B (dashed).}
\label{fig:recall}
\end{figure}
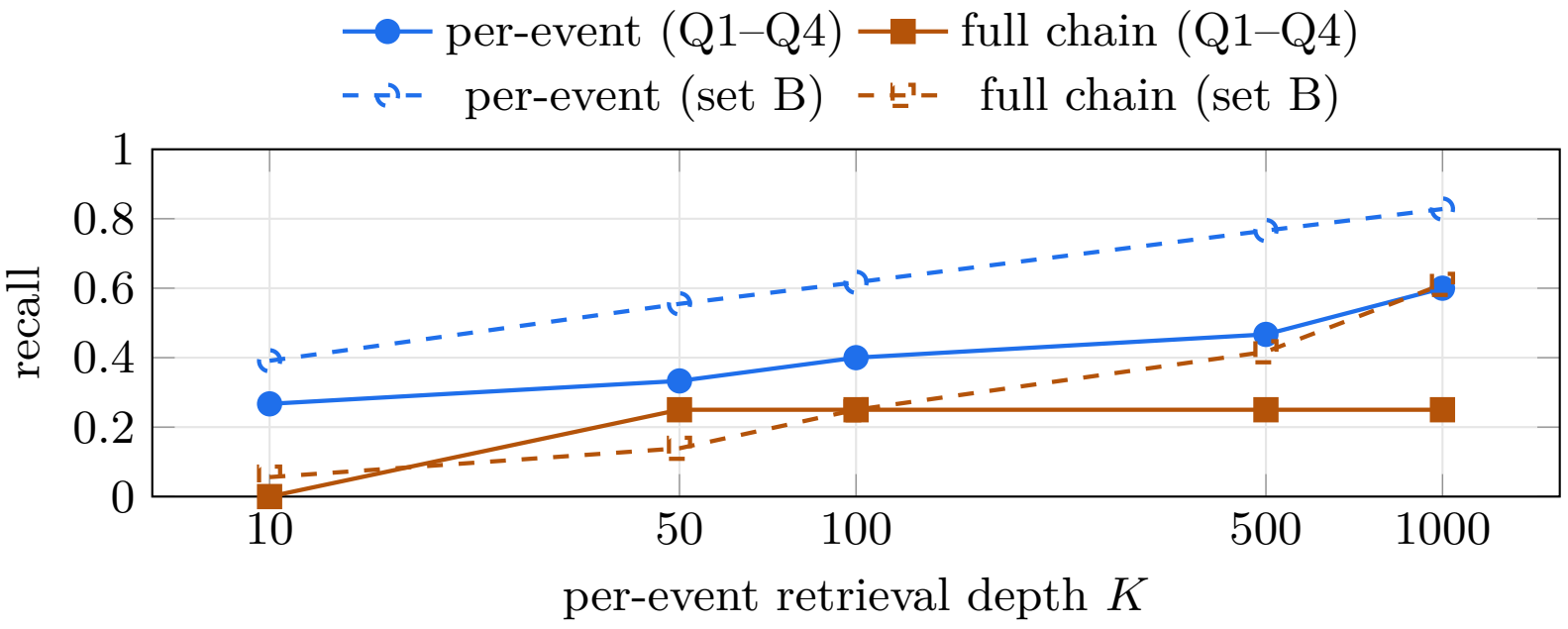

\paragraph{Previous pipeline.} TEMPO-P improves R@1 on set B from 0.11 to 0.36 over the
pipeline it replaced, and the rank of Q5 from 22 to 3. The two pipelines differ in candidate
construction, scoring density and localization at once, so this comparison does not isolate
the contribution of candidate union and dense scoring. Fig.~\ref{fig:recall} indicates where
the previous pipeline loses: a video can only be selected if all of its events appear among
the per-event top-$K$ hits, and deeper retrieval raises per-event recall much faster than
this full-chain recall. On set B, $K=100$ covers 62\% of the visual events but only 25\% of
the complete chains, and even $K=1000$ covers 61\% of the chains; on Q1--Q4 an abstract event
such as ``brushing oil onto the pan'' never enters the top-1000. TEMPO-P avoids this bound by
construction, since it scores every keyframe of a candidate video.

\paragraph{Cost.} Dense scoring dominates: 50.5\,s per query on CPU for TEMPO-P and 42.3\,s
for the visual-only DP; on a laptop GPU (NVIDIA RTX~4050) TEMPO-P takes under 10\,s.

\paragraph{Paired evaluation and uncertainty.} On set B, TEMPO-P has 13 rank-1 successes
(Wilson 95\% interval $[0.22,0.52]$), against 7 for the visual-only DP ($[0.10,0.35]$) and 4
for the previous pipeline ($[0.04,0.25]$). Against the visual-only DP, the paired comparison
gives six wins and no losses, an absolute R@1 gain of 0.17 (query-level bootstrap 95\%
interval $[0.06,0.31]$; unadjusted exact McNemar $p=0.031$). Five of the six additional
successes are Text queries and one is a +OCR query; on the 23 queries without text-only
events the difference is one success (8/23 vs.\ 7/23, $p=1.00$), so the gain does not
indicate better visual alignment. Against the previous pipeline, TEMPO-P has 12 wins and 3
losses, a gain of 0.25 ($[0.06,0.44]$; unadjusted $p=0.035$). The compactness penalty
($\lambda=0$: 7 wins, 4 losses, $p=0.55$) and keyword phrasing (3 wins, 1 loss, $p=0.63$)
show no significant paired difference. These $p$-values are not corrected for multiple
comparisons (with Holm's correction neither of the two smallest stays below 0.05), and the
query-level bootstrap ignores that queries were written in groups of six by the same team;
we therefore read the absolute differences and intervals, not significance, as the main
result.

\subsection{Error Analysis}
\label{sec:res-errors}

Table~\ref{tab:errors} classifies every query of set B by the stage at which TEMPO-P fails:
13 queries are correct at rank~1, 6 have a correct tuple at a lower rank (ranking), 15 have
the target video but no correct tuple (localization), and 2 miss the target video
(retrieval). In the returned target videos, 99 of 136 events lie within the tolerance (84 at
offset 0). Of the 37 events outside it, 21 are within 300 frames (10--12\,s) of the
reference; a substantial fraction of localization errors thus occurs within a short temporal
range, although frame displacement alone does not establish whether the selected shots are
adjacent to the reference shot. Of the 15 localization failures, eight miss exactly one event
and seven miss two or more. Five of the eight single misses concern the \emph{first} event of
the sequence. The first event is also the most frequent single miss of the visual-only DP
(four of seven) and remains frequent without the compactness penalty (three of seven), so
the pattern is not caused by the penalty (Sec.~\ref{sec:cases}).

\paragraph{Where the previous pipeline is better.} Although TEMPO-P improves overall R@1, the
previous pipeline solves at rank~1 three queries that TEMPO-P does not: a purely visual query
for which TEMPO-P ranks the correct tuple 30th, and both queries whose target video TEMPO-P
does not return. Both are Text queries; one is defined by English idioms on lecture slides,
whose cues were verified to be recognized. This reveals a remaining failure mode in candidate
discovery or video-level ranking. One possible explanation is that a text-only event
contributes at most $\beta$ to $J^\star_\lambda$, too little for the target video to survive
the top-$K_v$ selection; this hypothesis requires verification with the candidate and score
traces.

\begin{table}[h]
\centering\scriptsize
\setlength{\tabcolsep}{4pt}
\caption{Outcome of each query of set B (counts). ``Video, 1 miss'': target video returned,
best tuple misses one event; ``Video, $\ge$2 misses'': two or more events missed.}
\label{tab:errors}
\begin{tabular}{@{}lcccccc@{}}
\toprule
Method & R@1 & R@2--10 & R@$>$10 & Video, 1 miss & Video, $\ge$2 misses & No output for target\\
\midrule
TEMPO-P             & 13 & 4 & 2 & 8 & 7 & 2\\
TEMPO-P, keywords   & 11 & 4 & 0 & 6 & 13 & 2\\
Visual-only DP      &  7 & 0 & 0 & 7 & 9 & 13 (all Text)\\
\bottomrule
\end{tabular}
\end{table}

\subsection{Robustness}
\label{sec:res-robust}

\paragraph{Parameters.} Table~\ref{tab:robust} varies $\beta$ and $\lambda$ on set B. $\beta$
affects only queries with textual cues, and $\beta\in\{0.3,0.5\}$ give identical results.
Halving $\lambda$ changes nothing, while doubling it lets the penalty outweigh similarity
differences (R@1 0.19). The fixed defaults lie on a plateau rather than on a tuned optimum.

\paragraph{Query phrasing.} With keyword-only descriptions, R@1 drops from 0.36 to 0.31,
mostly on purely visual queries (0.42$\to$0.25): verbs and relations such as ``is poured
into'' distinguish moments within the same video, and the number of queries with two or more
missed events nearly doubles (Table~\ref{tab:errors}). Text-defined events are unaffected,
since their cues are unchanged. The visual-only DP degrades more (0.19$\to$0.11).

\begin{table}[h]
\centering\scriptsize
\setlength{\tabcolsep}{4pt}
\caption{Robustness on set B to parameters and query phrasing (R@1 by type, R@1 and R@10
overall). Defaults: $\beta=0.3$, $\lambda=0.005$.}
\label{tab:robust}
\begin{tabular}{@{}lccccc@{}}
\toprule
Variant & Vis. & +OCR & Text & R@1 & R@10\\
\midrule
TEMPO-P (defaults)        & 0.42 & 0.27 & 0.38 & 0.36 & 0.47\\
$\beta=0.1$ / $\beta=0.5$ & 0.42 / 0.42 & 0.27 / 0.27 & 0.31 / 0.38 & 0.33 / 0.36 & 0.44 / 0.47\\
$\lambda=0.0025$ / $\lambda=0.01$ & 0.42 / 0.08 & 0.27 / 0.18 & 0.38 / 0.31 & 0.36 / 0.19 & 0.47 / 0.36\\
\midrule
TEMPO-P, keyword queries  & 0.25 & 0.27 & 0.38 & 0.31 & 0.42\\
Visual-only DP, keyword queries & 0.25 & 0.09 & n.e. & 0.11 & --\\
\bottomrule
\end{tabular}
\end{table}

\paragraph{Unverified textual cues.} Set B assumes that cues are recognized. The
single-event test (set C-iii, Table~\ref{tab:cues}) drops this assumption. For 5 of the 17
pre-registered cues, neither OCR nor ASR search returns the target moment at any depth
(e.g.\ ``\textit{nuoc dua}'', coconut water, shown in a stylized red subtitle), so an
evidence-only event built from such a cue would have no correct candidate at all; and
standalone OCR or ASR search finds the target within 100 results for only 35\% and 12\% of
the queries. Using the cue as a hard filter on semantic results \emph{lowers} R@1 from 0.35
to 0.18 (OCR) or 0.24 (ASR), because an unrecognized cue removes the correct keyframe.
Adding the cue as soft evidence ($s+\beta e$, as in TEMPO-P) also lowers R@1, to 0.29, and
raises R@10 from 0.47 to 0.53. Soft evidence is thus the safer way to use a cue, but it does
not recover an event the recognizers miss, and this directly limits text-defined events,
whose score is the evidence alone.

\begin{table}[h]
\centering\scriptsize
\setlength{\tabcolsep}{5pt}
\caption{Single-event queries with an unverified textual cue (set C-iii, 17 queries;
semantic depth 100). The oracle selects, per query, the better of the OCR and ASR filters.}
\label{tab:cues}
\begin{tabular}{@{}lccc@{}}
\toprule
Method & R@1 & R@10 & R@100\\
\midrule
Semantic search only                         & \textbf{0.35} & 0.47 & \textbf{0.53}\\
OCR search only / ASR search only            & 0.06 / 0.00 & 0.18 / 0.06 & 0.35 / 0.12\\
Semantic + OCR filter / + ASR filter         & 0.18 / 0.24 & 0.29 / 0.35 & 0.29 / 0.35\\
Semantic + oracle filter                     & 0.29 & 0.47 & 0.47\\
Semantic + soft evidence ($s+\beta e$)       & 0.29 & \textbf{0.53} & \textbf{0.53}\\
\bottomrule
\end{tabular}
\end{table}

%% file: secs/cases.tex
\section{Case Studies and Limitations}
\label{sec:cases}

\begin{figure}[h]
\centering\scriptsize
\setlength{\tabcolsep}{1pt}
\begin{tabular}{cccccc}
\includegraphics[width=.163\linewidth]{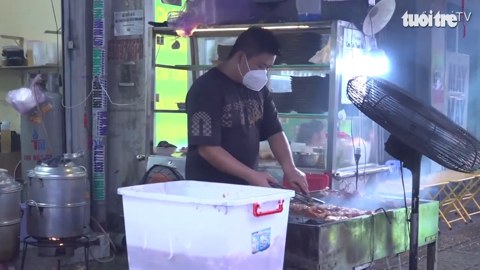} &
\includegraphics[width=.163\linewidth]{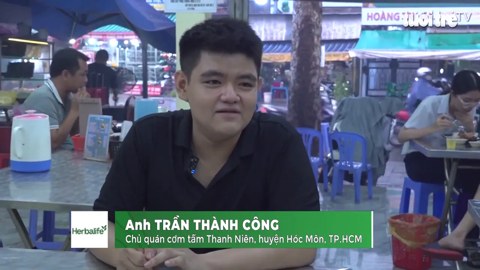} &
\includegraphics[width=.163\linewidth]{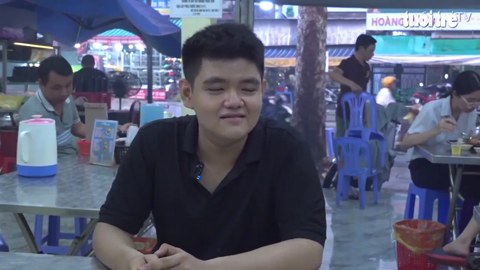} &
\includegraphics[width=.163\linewidth]{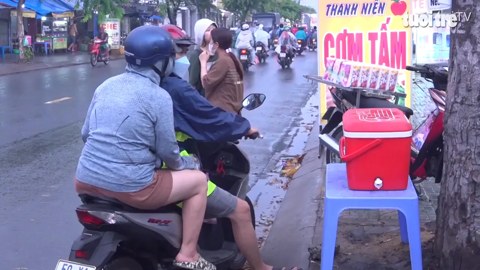} &
\includegraphics[width=.163\linewidth]{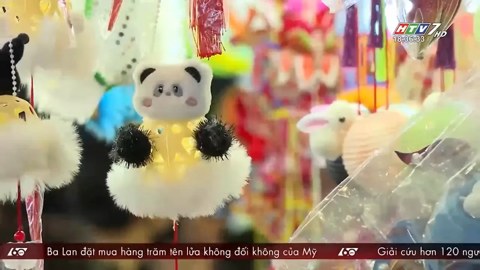} &
\includegraphics[width=.163\linewidth]{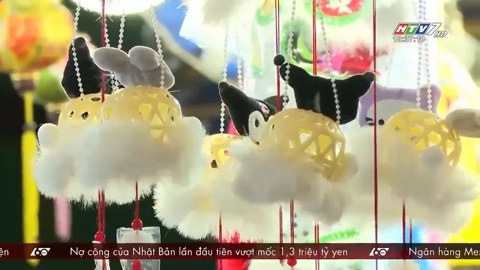}\\
(a) Q5 $E_1$, 626 & (b) Q5 $E_2$, 1268 & (c) visual $E_2$, 1457 & (d) Q5 $E_3$, 2058 &
(e) Q2 $E_4$, 9758 & (f) $\lambda{=}0$, 10673
\end{tabular}
\caption{Keyframes (frame indices) of two organizer queries. Q5: the second event is defined
by the on-screen caption in (b); a visual description of it selects (c), later in the same
interview and without the caption. Q2: the annotated last event (e) and the look-alike shot
(f) selected without the compactness penalty.}
\label{fig:cases}
\end{figure}

\paragraph{\textbf{Case 1: a text-only event.}} Q5 has three events: a man in black grilling
meat with two pairs of tongs; the interview introducing the stall owner, identified by the
caption ``\textit{com tam Thanh Nien}'' (the stall's name); and two customers on a motorbike
waiting to buy rice. The second event has no distinctive appearance. Written as a visual
description, it is aligned to a frame of the same interview 189 frames after the annotated
moment, where the caption is no longer shown (Fig.~\ref{fig:cases}c). Written as an
evidence-only event, $\sigma_2=\beta\,e(q_2,f)$ is non-zero only around the caption
(Fig.~\ref{fig:cases}b), the dynamic program is forced through it, and TEMPO-P returns the
correct tuple at rank~3. The previous pipeline finds it only at rank~22, and a visual-only alignment cannot express the query. Set B contains 13 queries of
this kind, of which TEMPO-P retrieves five at rank~1.

\paragraph{\textbf{Case 2: localization errors.}} Two kinds of localization error remain.
The first is a look-alike shot. In Q2 (four visual events at a Tet decoration stall), without
the compactness penalty the best tuple takes the last event, a toy panda with a glowing belly
(Fig.~\ref{fig:cases}e), from a shot of hanging plush lanterns about 900 frames later (f), and
the correct tuple drops from rank~1 to rank~4; the penalty restores the compact alignment.
The second kind is not fixed by the penalty: the onset of the first event
(Sec.~\ref{sec:res-errors}). In one query of set B, the first event, ``the first close-up of
an elderly hand holding a stack of green banknotes'', is placed 172 frames outside its
reference shot by TEMPO-P, by TEMPO-P without the penalty and by the visual-only DP alike, while the other
three events are exact. The first event has no predecessor to constrain it, and descriptions
of the form ``the first moment when\dots'' ask for an onset that similar neighboring shots
also match; in such cases the error lies in event scoring, not in the alignment. Similarly,
the remaining failures on Q1 and Q4 are events with low visual similarity (an action on a
pan; jersey numbers defined arithmetically) rather than temporal errors.

\begin{figure}[h]
\centering
\fbox{\includegraphics[width=0.97\linewidth]{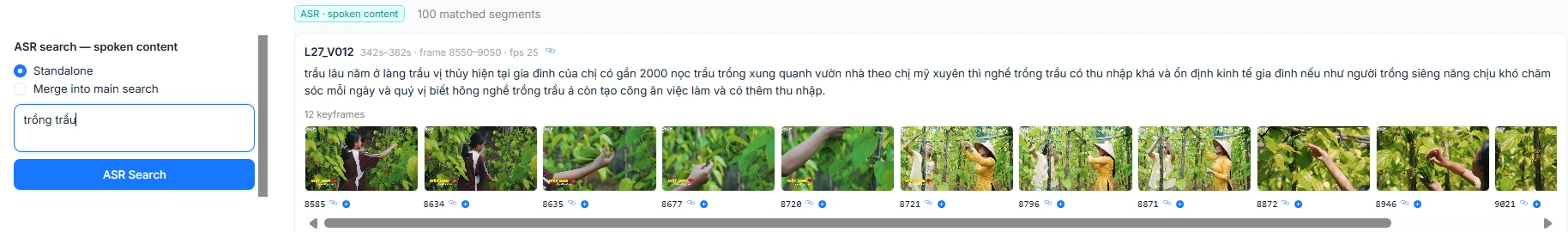}}
\caption{An answer found only in speech. ASR search for ``\textit{trong trau}'' (growing
betel) returns as its first segment the passage of video L27\_V012 (342--362\,s, frames
8550--9050) that contains the answer keyframe 8721; semantic search over the full query
does not return this moment among its top-1000 keyframes.}
\label{fig:asr}
\end{figure}

\paragraph{\textbf{Case 3: an event defined only by speech.}} Set B contains no speech cues,
so we illustrate the ASR evidence $e^{\mathrm{a}}$ on a single-event question about a
report filmed in the betel village of Vi Thuy, which asks which city the village belongs to
today. Semantic search does not return the answer moment among its top-1000 keyframes
(jina-embeddings-v5-omni or BEiT-3), and OCR search for the village name finds the video but
not the moment. The answer is only spoken: ASR search for ``\textit{trong trau}'' returns
the passage introducing the betel growers of Vi Thuy as its first segment
(Fig.~\ref{fig:asr}), from which the answer, Can Tho, follows. Because $e^{\mathrm{a}}$ marks every keyframe inside a matching segment, the same
cue would define an evidence-only event for TEMPO-P that covers the whole spoken passage
(here 12 keyframes) rather than a single frame; the dynamic program then chooses among them
using the neighboring events.

\paragraph{\textbf{Limitations.}} (i)~Set B was written blind to system outputs and after the
parameters were fixed, but by teams of the same laboratory, one of which is ours, rather than
by an external annotator; its OCR cues were verified, so results on text-defined events are an
upper bound under correct recognition. (ii)~ASR evidence is evaluated only on single-event
queries (Case~3 and Table~\ref{tab:cues}), since set B contains no speech cues.
(iii)~The component ablations in Table~\ref{tab:components} measure the effects of textual
scoring, dense scoring, candidate union and budget allocation, but the evaluation is too small
to characterize all interactions among them. (iv)~The evaluation is
small (5 + 36 multi-event queries; one query is 2.8 points of R@1 on set B), queries come in
groups of six per team, and our $p$-values are uncorrected; we report counts and intervals
rather than claims of significance. (v)~The results concern events within one
contiguous segment; on the pilot set, whose events were minutes apart, all compared methods
failed, and such long-range sequences remain open. (vi)~$\beta$, $\lambda$ and the evidence
weights were fixed by hand; sweeps show a plateau around the defaults, not an optimum.
(vii)~Dense scoring takes about 50\,s per query on CPU and needs a GPU (under 10\,s) for
interactive use.

%% file: secs/conclusion.tex
\section{Conclusion}
\label{sec:conclusion}

We studied ordered multimodal event retrieval, in which each event of a query may be
defined by visual content, on-screen text or speech, and proposed TEMPO-P. TEMPO-P builds
candidate videos as a union over events and modalities, scores every keyframe with visual
and OCR/ASR evidence in one event score, selects an ordered and compact path by an exact
dynamic program that is linear in the number of candidate keyframes, and distributes the
submission budget over the best videos. On 36 queries written after its parameters were
fixed, textual evidence leaves visual alignment unchanged, improves R@1 on queries with OCR
cues, and makes queries with text-defined events expressible; the full method also outperforms
the previous per-event pipeline. Component ablations show that removing textual scoring, dense
scoring or candidate union reduces R@1, while removing budget allocation leaves R@1 unchanged
but lowers R@10. These effects should be interpreted in light of the small, internally constructed
evaluation set. Remaining errors concentrate on the onset of the first event, keyword-only
descriptions hurt visual events, and a cue that OCR or ASR does not recognize cannot be recovered
by the alignment.

Future work includes an externally annotated test set with misrecognized and spoken cues,
robust evidence functions (e.g.\ phonetic or embedding-based text matching), further study of
interactions among retrieval components, and learning $\beta$, $\lambda$ and the evidence
weights from interaction logs collected by the retrieval system.

%% file: secs/ack.tex
\section{Acknowledgement}
We sincerely thank Ho Chi Minh City University of Technology -- VNU--HCM for supporting this research. We also extend our gratitude to HCMUT EE Machine Learning \& IoT Lab for their support of the team's experimental work. 